\documentclass[%
 reprint,
superscriptaddress,
 amsmath,amssymb,
 aps,
pra,
longbibliography,
]{revtex4-2} 

\usepackage{graphicx}
\usepackage{dcolumn}
\usepackage{bm}
\usepackage{xcolor}
\usepackage{mathtools}

\begin{document}


\title{Resonant Excitation of Structured Plasma Waves}

\author{J.P. Palastro}
\email{jpal@lle.rochester.edu}
\affiliation{
Laboratory for Laser Energetics, University of Rochester, Rochester, New York 14623-1299 USA}

\author{D. Chakraborty}
\affiliation{Department of Mechanical Engineering, Stanford University, Stanford, California 94305, USA}

\author{R. Almeida}
\affiliation{GoLP/Instituto de Plasmas e Fusão Nuclear, Instituto Superior Técnico, Universidade de Lisboa, Lisbon 1049-001, Portugal}

\author{S. Cao}
\affiliation{Department of Mechanical Engineering, Stanford University, Stanford, California 94305, USA}

\author{A.L. Elliott}
\affiliation{
Laboratory for Laser Energetics, University of Rochester, Rochester, New York 14623-1299 USA}

\author{A. Konzel}
\affiliation{
Laboratory for Laser Energetics, University of Rochester, Rochester, New York 14623-1299 USA}

\author{J. Vieira}
\affiliation{GoLP/Instituto de Plasmas e Fusão Nuclear, Instituto Superior Técnico, Universidade de Lisboa, Lisbon 1049-001, Portugal}

\author{M. R. Edwards}
\affiliation{Department of Mechanical Engineering, Stanford University, Stanford, California 94305, USA}

\date{\today}

\begin{abstract}
In resonance absorption, an electromagnetic pulse obliquely incident on a plasma with a density gradient excites an electron plasma wave through linear mode conversion. Here we show that this process enables a direct mapping of electromagnetic structure onto electrostatic structure. Fluid and particle-in-cell simulations demonstrate the mapping for pulses carrying spatiotemporal orbital angular momentum, with the excited plasma waves inheriting the structure of the incident pulses. These results establish mode conversion as a mechanism for spatiotemporal control of electrostatic waves.
\end{abstract}
              
\maketitle


Maxwell’s equations admit an extraordinary range of solutions. As one of the most prominent classes of solutions, electromagnetic pulses exhibit diverse structures enabled by nearly limitless arrangements of their spatial and temporal amplitudes and phases (or their spectral equivalents) and polarization \cite{Forbes2021,Piccardo2025,Fang2025}. These degrees of freedom can be manipulated independently to produce pulses with familiar features such as linear, circular, or elliptical polarization, tailored transverse or temporal profiles, or chirps. More recently, however, there has been growing interest in pulses with exotic structures that often rely on correlations between multiple degrees of freedom. These include pulses with phase or polarization vortices, exemplified by orbital-angular-momentum beams \cite{allen1992,Yao2011}, spatiotemporal optical vortices \cite{Bliokh2012,Chong2020,Hancock2021,konzel2026}, and skyrmionic structures \cite{Shen2021,Shen2024}, as well as pulses with engineered spatiotemporal couplings, such as space-time wavepackets \cite{kondakci2019,Yessenov2020,Yessenov2022}, flying-focus pulses \cite{Palastro2018FF, Palastro2020,Ambat2023}, and optical knots \cite{Ferrer2021,Li2023}.

Electrostatic waves offer another prominent class of solutions capable of supporting diverse structures \cite{Mendonca2009,Chen2017,Vieira2018,Blackman2019,Wu2019,Palastro2024}. Despite the importance of electrostatic waves in fusion \cite{Tang1978,Drake1984}, accelerators \cite{Tajima1979,Esarey2009}, and astrophysical \cite{Scarf1979,Asseo1998}, solar \cite{Gurnett1976}, and ionospheric plasmas \cite{Isham1999}, structured electrostatic waves have received considerably less attention than their electromagnetic counterparts. This disparity can be attributed, in part, to the difficulty of generating such waves. In laser-plasma interactions, structured electrostatic waves have typically been generated using the ponderomotive force exerted by structured laser pulses, either impulsively or through beat-wave excitation \cite{Mendonca2009,Vieira2018,Blackman2019,Palastro2024,Le2025}. However, because the ponderomotive force depends nonlinearly on the pulse amplitude, these methods cannot directly map the structure of a laser pulse onto the electrostatic wave and can introduce additional sidebands and harmonics.

\begin{figure}
\includegraphics[width=0.45\textwidth]{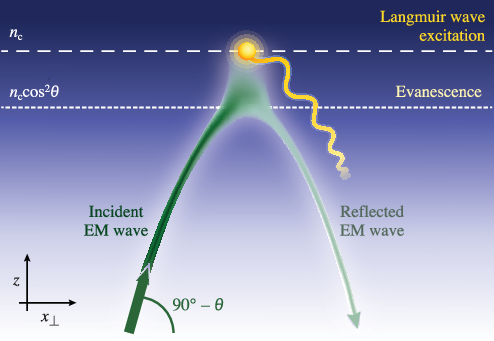}
\caption{Resonant Langmuir wave (LW) excitation driven by an electromagnetic (EM) wave. A p-polarized, obliquely incident EM wave propagates up a plasma-density ramp to its turning point and reflects. The evanescent field reaches the critical surface, where it excites a LW. The LW propagates down the density ramp and is damped.}
\label{fig:f1}
\end{figure}

Resonance absorption provides a linear excitation mechanism that allows for a direct mapping of electromagnetic structure onto an electrostatic wave \cite{Piliya1966,Freidberg1972,Forslund1975,Estabrook1975,Manes1977,Estabrook1978,Hinkel-Lipsker1989,Igumenshchev2007,Palastro2018RA}. Resonance absorption occurs when a p-polarized electromagnetic wave obliquely incident on a plasma-density gradient tunnels past its turning point and resonantly excites a Langmuir wave (electron plasma wave) at the critical surface (Fig.~\ref{fig:f1}). This collisionless transfer of electromagnetic energy to electrostatic energy plays an important role in systems ranging from inertial-confinement-fusion plasmas \cite{Manes1977,Estabrook1978,Igumenshchev2007} to the ionosphere \cite{Mjolhus1990,Gondarenko2003,Gondarenko2009} and space plasmas \cite{Davila1987,Cally2010}.


Here, we demonstrate that resonance absorption enables the direct transfer of nontrivial electromagnetic structure onto an electrostatic wave. A reduced model of resonant Langmuir wave excitation provides a mapping between the spectral content of a driving electromagnetic pulse and the Langmuir wave. Three-dimensional simulations based on a linear fluid model illustrate this mapping through the excitation of a Langmuir wave that inherits the spatiotemporal phase vortex and transverse orbital angular momentum of a driving electromagnetic pulse. To our knowledge, the resulting structure represents the first demonstration of a freely propagating spatiotemporal electrostatic phase vortex isolated from its electromagnetic driver (cf. the polaritons of Ref.~\cite{Le2025}). Two-dimensional particle-in-cell (PIC) simulations confirm the vortex excitation. More generally, this mechanism enables the generation of Langmuir waves with longitudinal orbital angular momentum, light-spring-like structures, or moving foci, opening new possibilities for spatiotemporal control of electrostatic waves.

Figure \ref{fig:f1} illustrates the process of resonance absorption for the simplest case of a Langmuir wave excited by a monochromatic electromagnetic (EM) plane wave. The driving EM wave has a frequency $\omega_\mathrm{D}$ and is incident on a preformed plasma at an angle $\theta$ with respect to the $z$ axis. The incident wave has a polarization component in the plane defined by its wavevector and the $z$ axis. The preformed plasma density $n_0(z)$ increases along $z$, giving a local plasma frequency $\omega_\mathrm{p}(z) = \sqrt{e^2n_0(z)/m\epsilon_0}$, where $m$ is the electron mass. From the local EM dispersion relation, $\omega_\mathrm{D}^2=\omega_\mathrm{p}^2(z) + c^2k_\mathrm{D}^2(z)$, the longitudinal wavenumber of the wave is 
\begin{equation}\label{eq:kzEM}
k_{\mathrm{D}z}(z) = \frac{\omega_\mathrm{D}}{c}\sqrt{\cos^2\theta - \frac{n_0(z)}{n_\mathrm{cD}}},
\end{equation}
where $n_\mathrm{cD} = m\varepsilon_0\omega_\mathrm{D}^2/e^2$ is the critical density for the frequency $\omega_\mathrm{D}$ and $k_{\mathrm{D}\perp} = (\omega_\mathrm{D}/c)\sin\theta$ has been used. The longitudinal wavenumber decreases as the wave propagates up the density ramp. At the turning point, where $n_0(z) = n_\mathrm{cD}\cos^2\theta$, the longitudinal wavenumber vanishes. The incident wave is reflected, while an evanescent field penetrates into the higher-density plasma.

The longitudinal component of the evanescent electric field drives electron oscillations that resonantly excite a Langmuir wave (LW) at the critical surface, where $\omega_\mathrm{p}(z) = \omega_\mathrm{D}$. The frequency and wavevector of the LW are determined by the phase-matching conditions and local LW dispersion relation, $\omega_\mathrm{L}^2=\omega_\mathrm{p}^2(z) + 3v_T^2k_\mathrm{L}^2(z)$:
\begin{subequations}
\label{eq:matching}
\begin{gather}
\omega_\mathrm{L} = \omega_\mathrm{D} \\
\mathbf{k}_{\mathrm{L}\perp} = \mathbf{k}_{\mathrm{D}\perp} \\
k_{\mathrm{L}z}(z) = -\frac{\omega_{\mathrm{D}}}{\sqrt{3}v_T}\sqrt{1 - \frac{3v_T^2}{c^2}\sin^2\theta - \frac{n_0(z)}{n_\mathrm{cD}}},
\end{gather}
\end{subequations}
where $v_T = \sqrt{k_\mathrm{b}T/m}$ is the electron thermal velocity and $T$ is the temperature. The LW is evanescent between the critical surface and its turning point, which is located at a slightly lower density $n_0(z) = n_\mathrm{cD}[1-(3v_T^2/c^2)\sin^2\theta]$. As a result, the LW propagates down the density ramp, where its phase velocity  decreases and Landau damping becomes  progressively stronger.

\begin{figure}
\includegraphics[width=0.5\textwidth]{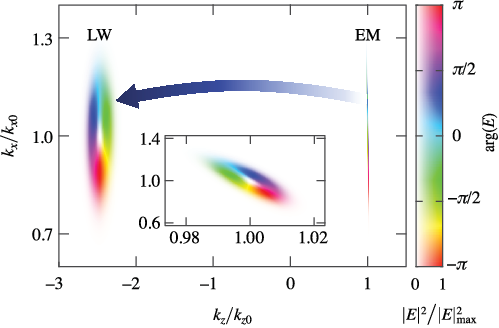}
\caption{Spectral mapping of the phase (color scale) and amplitude (brightness) of an electromagnetic spatiotemporal vortex pulse (EM, right) to a resonantly excited Langmuir wave (LW, left). The inset shows a magnified view of the incident EM pulse spectrum. The axes are normalized by the incident wavevector components of the EM pulse. The parameters are the same as those used in Fig. 3.}
\label{fig:f2}
\end{figure}

While the description above considers a single EM plane wave, it also applies to every plane wave composing an EM pulse. This follows from the linearity of resonance absorption, which allows each plane-wave component to independently excite a corresponding LW component. The amplitude of each excited LW component is linearly proportional to that of its driving EM component, while its frequency and wavevector are determined by the matching conditions in Eq.~\eqref{eq:matching}. Consequently, the superposition of excited LW components can inherit nontrivial structure from the driving EM pulse. Figure~\ref{fig:f2} illustrates this mapping in wavenumber space for the specific case of an EM pulse with a spatiotemporal vortex in the $x-z$ plane. 

The mapping illustrated in Fig.~\ref{fig:f2} uses the spectral phase and amplitude of the incident EM electric field to construct the LW spectrum. However, both the phase and amplitude of the EM field evolve during propagation toward its turning point due to plasma dispersion and collisional absorption, respectively. In addition, the fraction of EM energy converted to electrostatic energy depends on the frequency and incidence angle of the EM wave, as well as the plasma-density profile. A three-dimensional linear fluid model captures these effects, as well as propagation and Landau damping of the LW.

In vacuum, before entering the plasma ($z\leq0$), the electric field of the EM pulse can be expressed as a superposition of plane waves:
\begin{equation}\label{eq:EFinit}
\mathbf{E}_\mathrm{i}(\mathbf{x},t) = \frac{1}{8\pi^3}\int e^{i(\mathbf{k} \cdot \mathbf{x} - \omega t) }\bar{\mathbf{E}}_\mathrm{i}(\mathbf{k}_\perp,\omega) d\mathbf{k}_\perp d\omega + \mathrm{c.c.},  
\end{equation}
where $\mathbf{x} = (\mathbf{x}_\perp,z) =(x,y,z)$, $\mathbf{k} = (\mathbf{k}_\perp,k_z) = (k_x,k_y,k_z)$, $k_z = (\omega^2/c^2 - k_\perp^2)^{1/2}$, and the integral is over positive frequencies. The vector function $\bar{\mathbf{E}}_\mathrm{i}(\mathbf{k}_\perp,\omega)$ encodes the spectral phase and amplitude of each plane wave composing the pulse. The $z$-dependent spectral components evolve according to $\tilde{\mathbf{E}}_\mathrm{i}(\mathbf{k_\perp},z,\omega) = e^{ik_z z}\bar{\mathbf{E}}_\mathrm{i}(\mathbf{k}_\perp,\omega)$, such that $\tilde{\mathbf{E}}_\mathrm{i}(\mathbf{k_\perp},0,\omega) = \bar{\mathbf{E}}_\mathrm{i}(\mathbf{k}_\perp,\omega)$ at the plasma entrance.

Within the plasma $(z>0)$, the combined field of the laser pulse and plasma waves can be written as a superposition of $z$-dependent spectral components:
\begin{equation}\label{eq:EFtotal}
\mathbf{E}(\mathbf{x},t) = \frac{1}{8\pi^3}\int e^{i(\mathbf{k}_\perp \cdot \mathbf{x}_\perp - \omega t) }\tilde{\mathbf{E}}(\mathbf{k}_\perp,z,\omega) d\mathbf{k}_\perp d\omega + \mathrm{c.c.}.  
\end{equation}
The electric field drives a linear current density that, in turn, modifies the field. The spectral components of the current are given by
\begin{align}\label{eq:Jspect}
\tilde{\mathbf{J}} &=i\epsilon_0\omega\left(1-\epsilon\right)\tilde{\mathbf{E}} - i \frac{\epsilon_0c^2}{\omega} (1-\eta)
\tilde{\nabla} (\tilde{\nabla}\cdot\tilde{\mathbf{E}}), 
\end{align}
where $\tilde{\nabla} \equiv (i\mathbf{k}_\perp,\partial_z)$, 
\begin{equation}\label{eq:eps}
\epsilon = 1 - \frac{\omega_p^2}{\omega(\omega + i \nu_\mathrm{ei})}
\end{equation}
is the cold-plasma permittivity,
\begin{equation}\label{eq:eta}
\eta = 1-3\frac{v_T^2}{c^2}\frac{\omega}{[\omega + i (\nu_\mathrm{ei}+\nu_\mathrm{ld})]}
\end{equation}
incorporates the thermal correction, and
$\nu_\mathrm{ei}(z)$ and $\nu_\mathrm{ld}(z)$ denote the electron-ion collision frequency and Landau damping rate, respectively (see End Matter). Functional dependencies in Eqs.~\eqref{eq:Jspect}–\eqref{eq:eta} and subsequent expressions are omitted unless needed for clarity.

The evolution of the combined field is governed by Maxwell's equations. Eliminating the magnetic field and separating the transverse and longitudinal components yields
\begin{align}
\left(\partial_z^2 - k_\perp^2 + \frac{\omega^2}{c^2}\epsilon\right)\tilde{\mathbf{E}}_\perp &= \eta\left[i\mathbf{k}_\perp \partial_z \tilde{E}_z - (\mathbf{k}_\perp \mathbf{k}_\perp)\tilde{\mathbf{E}}_\perp \right] \label{eq:Ecompsa} \\
\left(\partial_z^2 - k_\perp^2 + \frac{\omega^2}{c^2}\epsilon\right)\tilde{E}_z &=  \eta\partial_z (\tilde{\nabla} \cdot \tilde{\mathbf{E}}), \label{eq:Ecompsb}
\end{align}
where $(\mathbf{k}_\perp \mathbf{k}_\perp)$ denotes an outer product. The vacuum boundary condition at $z=z_\mathrm{b} \leq 0$,
\begin{equation}\label{eq:BC}
(\partial_z + i k_z) \tilde{\mathbf{E}}|_{z_\mathrm{b}}  = 2ik_z\tilde{\mathbf{E}}_\mathrm{i}|_{z_\mathrm{b}},
\end{equation}
connects the structure of the incident pulse to EM wave propagation and LW excitation in the plasma. Once the field components are obtained for a prescribed incident field $\bar{\mathbf{E}}_\mathrm{i}$, the spectral electron-density perturbation $\delta\tilde{n}$ and electrostatic potential $\tilde{\phi}$ of the LW can be calculated from $\delta\tilde{n} = -(\epsilon_0/e)\tilde{\nabla}\cdot \tilde{\mathbf{E}}$ and $\tilde{\nabla}^2\tilde{\phi} = (e/\epsilon_0)\delta\tilde{n}$, respectively.

Here, the incident EM pulse has a first-order spatiotemporal phase vortex and is polarized in the $x-z$ plane. The individual field components are given by $\bar{E}_{\mathrm{i}x} = k_z\bar{\mathcal{E}}_{\mathrm{i}X}/K_Z$ and $\bar{E}_{\mathrm{i}z} = -k_x\bar{\mathcal{E}}_{\mathrm{i}X}/K_Z$, where 
\begin{equation}\label{eq:Ei}
\begin{split}
\bar{\mathcal{E}}_{\mathrm{i}X} = & \;\mathcal{E}_0\left[wK_X + i\tau(\omega-\omega_0)\right] \\
&\times\exp\left[-\tfrac{1}{4}w^2(K_X^2 + k_y^2) -\tfrac{1}{4}\tau^2(\omega-\omega_0)^2 \right]
\end{split}
\end{equation}
is the transverse component of the field in a coordinate system whose $Z$ axis is aligned with the pulse propagation direction: $(K_X,K_Z) = (k_x\cos\theta - k_z\sin\theta,k_x\sin\theta + k_z\cos\theta)$, $w$ is the spot size, $\tau$ is the duration, and $\omega_0$ is the central frequency. 

\begin{figure}
\includegraphics[width=0.45\textwidth]{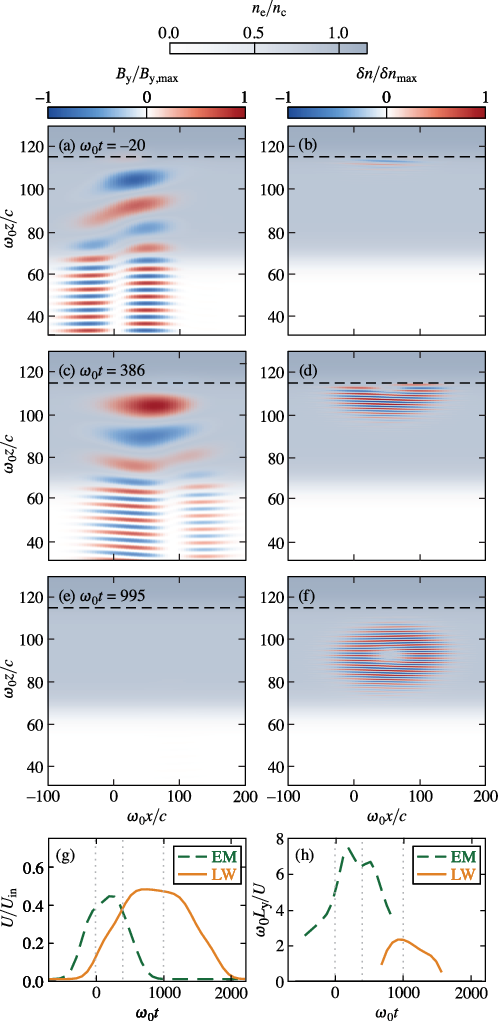}
\caption{Propagation and reflection of the electromagnetic (EM) vortex, shown by the normalized out-of-plane magnetic field $B_y$ (a,c,e; left), and excitation and propagation of the Langmuir wave (LW) vortex, shown by the normalized density perturbation $\delta n$ (b,d,f; right). The dashed line indicates the critical surface, and $\omega_0t=0$ corresponds to the peak of the incident pulse reaching the turning point. (g) EM and LW energies within the simulation domain normalized to the total incident EM pulse energy $U_\mathrm{in}$. Because the incident pulse is longer than the simulation domain, its full energy is never contained within the domain. (h) Normalized out-of-plane angular momentum of the EM pulse and LW, evaluated in their respective center-of-energy frames. The EM pulse exhibits a transient increase in normalized angular momentum during reflection. The simulation parameters are $\theta = 12^{\circ}$, $\omega_0\tau = 320$, $\omega_0w/c = 62.8$, $\omega_0\lambda_\mathrm{d}/c = 6.27\times10^{-2}$, and $\omega_0\mathcal{Z}/c = 41$, where $\lambda_\mathrm{d}$ and $\mathcal{Z}$ are the electron Debye length and density scale length at the critical surface for $\omega_0$, respectively.}
\label{fig:f3}
\end{figure}

Figure~\ref{fig:f3} shows that the EM vortex pulse (left) excites an electrostatic vortex (right) at the critical surface (dashed line). The incident pulse propagates toward its turning point (a), where it reflects (c). Because the evanescent field transfers energy to the LW at the critical surface, the reflected EM pulse has a reduced amplitude. The structured LW gradually emerges from the critical surface (d) and propagates in the negative $z$ direction through a uniform-density region (f), before entering a lower density region where Landau damping becomes significant. As shown in (g), the LW acquires approximately $45\%$ of the total incident EM energy ($U_\mathrm{in}$). This is consistent with plane-wave resonance absorption theory for the simulated incidence angle $\theta = 12^{\circ}$ and critical-surface scale length $\omega_0\mathcal{Z}/c = 41$ when accounting for collisional absorption \cite{Hinkel-Lipsker1989}. 

The spatiotemporal angular momentum of an electromagnetic or electrostatic pulse is defined as the intrinsic angular momentum transverse to the propagation axis in the center-of-energy frame. For a quasi-monochromatic, paraxial pulse in a uniform dispersive medium, the normalized spatiotemporal angular momentum is given by
\begin{equation}\label{eq:nLy}
\frac{\omega_0L_y}{U} = \frac{\gamma}{2} + \left(1-\frac{v_g}{v_\phi}\right)\frac{1}{2\gamma},
\end{equation}
where $U$ is the pulse energy, $\gamma = v_g\tau/w$ is the spatiotemporal aspect ratio, and $v_g$ and $v_\phi$ are the group and phase velocities, respectively \cite{Bliokh2023,Le2025}. The initial normalized angular momentum of the EM pulse is consistent with its vacuum spatiotemporal aspect ratio $\omega_0L_y/U = \frac{1}{2}\gamma = 2.5$ [Fig.~\ref{fig:f3}(h)]. The transient increase during reflection arises from the spatial separation of the incident and reflected portions of the pulse, which increases the intrinsic angular momentum of the combined field. For the LW, the group and phase velocities are evaluated from the local dispersion relation $\omega^2=\omega_\mathrm{p}^2(z) + 3v_T^2k^2(z)$. In the uniform-density region, the LW has a normalized angular momentum of $\omega_0L_y/U = 2.3$, slightly below the value of $2.7$ predicted by Eq.~\eqref{eq:nLy}. The discrepancy likely arises from the strong LW dispersion near the critical density and the associated limitations of the quasi-monochromatic approximation.

\begin{figure}
\includegraphics{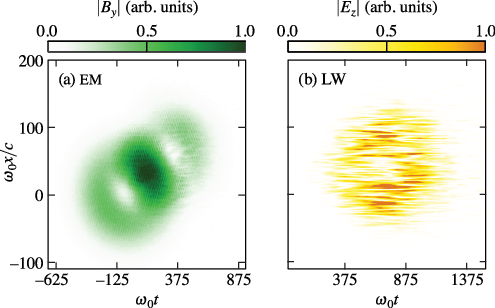}
\caption{Spatiotemporal structure of (a) the EM vortex ($B_y$) and (b) the excited LW vortex ($E_z$) in a 2D PIC simulation at a fixed longitudinal location $\omega_0 z/c = 87$ in the uniform-density region. The time $\omega_0t=0$ corresponds to the peak of the incident pulse reaching the turning point. (a) The incident and reflected portions of the EM pulse, corresponding to the lower and upper features, respectively, interfere in the central region, producing the bright feature. (b) The lower group velocity of the LW results in a temporal delay relative to the reflected pulse. The spatial separation of the LW from the EM wave (see Fig.~\ref{fig:f3}) allowed the electrostatic contribution to $E_z$ to be isolated using spatial filtering. In both panels, the carrier oscillations at $\omega_0$ have been removed for visual clarity. The physical parameters were the same as in Fig.~\ref{fig:f3}: $\theta = 12^{\circ}$, $\omega_0\tau = 320$, $\omega_0w/c = 62.8$, $\omega_0\lambda_\mathrm{d}/c = 6.27\times10^{-2}$, and $\omega_0\mathcal{Z}/c = 41$. }
\label{fig:f4}
\end{figure}

To test the predictions of the theory and fluid model, 2D PIC simulations were conducted using  EPOCH \cite{Arber2015epoch} (see End Matter for details). In addition to the resonance absorption physics captured by the fluid model, the PIC simulations account for kinetic effects, including the evolution of particle distribution functions, as well as other possible wave excitation mechanisms. The physical parameters were identical to those used in the fluid simulations. 

Figure~\ref{fig:f4} shows the spatiotemporal structure of the EM pulse (left) and the excited LW vortex (right) as functions of time and transverse position ($x$) at a fixed longitudinal position in the uniform-density region. The lower and upper features of the EM pulse correspond to its incident and reflected portions, respectively, with the interference between the two producing the central feature. Although particle noise in the PIC simulation results in a less distinct LW vortex than in the fluid simulations, the characteristic vortex structure is still evident.

In summary, we have shown that resonance absorption enables the transfer of nontrivial electromagnetic structures to Langmuir waves. The linearity of resonance absorption in the regime considered here allows the spectral content of an EM pulse to be mapped onto the generated LW without introducing the harmonics or sidebands associated with nonlinear excitation mechanisms. The details of this mapping depend on the plasma conditions, which determine the efficiency of mode conversion and the propagation and damping of the waves. As a specific example, we demonstrated the excitation of a spatiotemporal electrostatic vortex by a spatiotemporal optical vortex (STOV) pulse. The electrostatic vortex acquired spatiotemporal angular momentum consistent with its dispersion. 

For incident pulses of sufficiently high amplitude, nonlinear effects can alter the propagation of the incident pulse, the background density profile, the resonance absorption process, and the subsequent evolution of the LW, potentially modifying the transferred structure. The amplitude limitations of the proposed mechanism are a subject for future investigation.

Beyond the example presented here, resonance absorption could enable the generation of LWs with longitudinal orbital angular momentum, moving focal points, or light-spring-like structures. More broadly, the ability to tailor the spatiotemporal structure of Langmuir waves could provide new ways to control electron acceleration, trapping, and energy transfer in plasmas. Future work will consider how Landau damping of structured electrostatic waves modifies the electron distribution functions, as well as methods for mitigating Landau damping and transporting these waves to lower densities without significant dissipation.


\begin{acknowledgments}
The authors thank D. Ramsey for discussions and H. Palmer for creative assistance with the figures. The work of J.P.P., A.L.E., and A.K. is supported by the Air Force Office of Scientific Research under Award Number FA95502618195, the Department of Energy National Nuclear Security Administration under Award Number DE-NA0004144, the University of Rochester, and the New York State Energy Research and Development Authority. The work of D.C., S.C., and M.R.E. is supported by the National Science Foundation under Award Number PHY-2541940. This report was prepared as an account of work sponsored by an agency of the US Government. Neither the US Government nor any agency thereof, nor any of their employees, makes any warranty, express or implied, or assumes any legal liability or responsibility for the accuracy, completeness, or usefulness of any information, apparatus, product, or process disclosed, or represents that its use would not infringe privately owned rights. Reference herein to any specific commercial product, process, or service by trade name, trademark, manufacturer, or otherwise does not necessarily constitute or imply its endorsement, recommendation, or favoring by the US Government or any agency thereof. The views and opinions of authors expressed herein do not necessarily state or reflect those of the US Government or any agency thereof.
\end{acknowledgments}

\bibliography{main} 

\appendix

\section{Simulation Details}

The fluid simulations include collisional damping ($\nu_\mathrm{ei}$) of both electromagnetic and electrostatic waves and Landau damping ($\nu_\mathrm{ld}$) of electrostatic waves. The $z$-dependent rates are given by
\begin{align}
\nu_\mathrm{ei}(z) &= \frac{4\sqrt{2\pi}}{3}\frac{Ze^4n_0(z)\ln \Lambda}{(4\pi\epsilon_0)^2m^{1/2}(k_\mathrm{b}T)^{3/2}} \\
\nu_\mathrm{ld}(z) &= \sqrt{\frac{\pi}{8}}\frac{\omega}{[k(z)\lambda_\mathrm{d}(z)]^3}\exp\left[-\frac{1}{2[k(z)\lambda_\mathrm{d}(z)]^2}-\frac{3}{2}\right],
\end{align}
where $Z$ is the ionization state,  $k(z)\lambda_\mathrm{d}(z) = [\omega^2/\omega_\mathrm{p}^2(z) - 1]^{1/2}/\sqrt{3}$ is the dimensionless LW wavenumber, and $\lambda_\mathrm{d}(z) = v_T/\omega_\mathrm{p}(z)$ denotes the local electron Debye length.

Both the fluid and PIC simulations use a plasma-density profile consisting of an initial density ramp, an intermediate plateau, and a second ramp leading to a higher-density plateau:
\begin{equation}
\begin{split}
n_0(z) = &\tfrac{1}{4}n_\mathrm{P1}\big[1 + \tanh(\tfrac{z-L_1}{\mathcal{Z}_\mathrm{R}})\big]^2 \\
+ &\tfrac{1}{4}(n_\mathrm{P2}-n_\mathrm{P1})\big[1 + \tanh(\tfrac{z-L_2}{\mathcal{Z}_\mathrm{R}})\big]^2
\end{split}
\end{equation}
where $n_\mathrm{P1}$ and $n_\mathrm{P2}$ are the densities of the first and second plateaus,  $L_1$ and $L_2 > L_1$ determine the longitudinal offsets of the density ramps, and $\mathcal{Z}_\mathrm{R}$ is the characteristic length scale of each ramp. In both simulations, $n_\mathrm{P1} = 0.9$, $n_\mathrm{P2} = 1.2$, $L_1 = 62.8$, $L_2 = 114$, and $\mathcal{Z}_\mathrm{R} = 6.91$. For these parameters, the logarithmic density scale length at the critical surface for the central frequency is $\mathcal{Z} = |d\ln(n_0)/dz|^{-1}_{z = z_\mathrm{cr}} \approx 5.9 \mathcal{Z}_\mathrm{R}$.

The fluid simulations solved Eqs.~\eqref{eq:Ecompsa} and \eqref{eq:Ecompsb} using a block Thomas algorithm. The incoming boundary conditions at $z = z_\mathrm{b}$ was given by Eq.~\eqref{eq:BC}. At the outgoing boundary, $\tilde{\mathbf{E}} = 0$ was imposed. The spectral field amplitudes were verified to be exponentially small beyond the second density ramp, ensuring that the outgoing boundary condition did not affect the solution. The longitudinal grid spacing was $\Delta z/\lambda_0 = 0.02$, where $\lambda_0 = 2\pi c/\omega_0$.

The two-dimensional PIC simulations were performed using EPOCH. The spatial resolution, $\Delta x/\lambda_0 = \Delta z/\lambda_0 = 0.011$, was sufficient to resolve the Debye length at the critical surface. The time step and total simulation time were $\omega_0 \Delta t = 0.19$ and $\omega_0 T = 3000$, respectively. The electrons were represented by 20 macroparticles per cell. The ions were modeled as a fixed neutralizing background. The maximum transverse electric field of the incident pulse was chosen to keep the interaction predominantly in the linear regime while maintaining a Langmuir wave signal above the particle noise level: $\max[e\mathbf{E}_\perp/(mc\omega_0)] = 0.027$.

\end{document}